\documentclass[twocolumn]{aastex701}

\usepackage{float}
\usepackage{multirow}
\usepackage{array}

\begin{document}

\title{Plasma Redistribution and Possible Mode Conversion in an Oscillating Filament}

\author[0000-0002-3301-4498]{Yue Fang}
\affiliation{State Key Laboratory of Solar Activity and Space Weather, School of Aerospace, Harbin Institute of Technology, Shenzhen 518055, China}
\email{fangyue101@qq.com}

\author[0000-0001-9493-4418]{Yuandeng Shen}
\affiliation{State Key Laboratory of Solar Activity and Space Weather, School of Aerospace, Harbin Institute of Technology, Shenzhen 518055, China}
\email[show]{ydshen@hit.edu.cn}

\author[0009-0003-7120-0333]{Jun Li}
\affiliation{State Key Laboratory of Solar Activity and Space Weather, School of Aerospace, Harbin Institute of Technology, Shenzhen 518055, China}
\email{2469342108@qq.com}

\begin{abstract}
Filament oscillations are an important solar phenomenon, offering a diagnostic of filament magnetic fields and insight into how energy is transferred in the solar atmosphere. However, it remains unclear how nearby magnetic structures modify these oscillations after their initial excitation. Using observations from the Solar Dynamics Observatory, we found that an extreme-ultraviolet wave associated with the X4.0 flare on 2025 November 14 simultaneously excited transverse oscillations in one filament and longitudinal oscillations in another. For the transversely oscillating filament, the velocity amplitude increased from about 29 to 43~km~s$^{-1}$ and the period shortened from 6.4 to 5.0~min as a neighboring coronal loop approached. As the loop receded, the velocity amplitude increased further to 61~km~s$^{-1}$ and the period lengthened to 8.3~min. The enhanced transverse disturbance propagated eastward along the filament as a kink wave at a projected phase speed of about 97~km~s$^{-1}$. During its passage, plasma in the filament was accelerated eastward, accumulating near the eastern end. As the flow weakened, some plasma moved westward and began oscillating longitudinally with a mean period of 53~min and a mean velocity amplitude of 12~km~s$^{-1}$. We propose that the kink wave's magnetic pressure gradient drove the eastward flow. Plasma accumulation strengthened the gas pressure gradient near the eastern end and further drove westward motion and excited the longitudinal oscillations. This study suggests that interaction with neighboring magnetic structures can amplify filament oscillations and promote nonlinear mode conversion.

\end{abstract}


\section{Introduction}

Solar filaments are cool, dense plasma structures embedded in the hot corona \citep{Mackay} and exhibit complex internal motions, including counterstreaming mass flows along fine threads \citep{Shen2015Counterstreaming}. Their oscillations provide diagnostics of the supporting magnetic field and a means of studying energy transfer in the solar atmosphere \citep{Tripathi2009Review,Arregui...2018LRSP...15....3A}. Filament oscillations are commonly classified as small-amplitude or large-amplitude oscillations using a velocity amplitude of about 10 km s$^{-1}$ \citep{lunagong2018ApJS..236...35L}. Transverse oscillations primarily involve displacements perpendicular to the filament spine, with magnetic tension providing the restoring force \citep{horizontal1969SoPh....6...72K}. Longitudinal oscillations involve motions along the spine \citep{jing2003ApJ...584L.103J}, for which gravity projected along dipped field lines can provide the dominant restoring force \citep{Longitudinal...750L...1L,Zhang2012Longitudinal,Luna2014Seismology}.

Large-amplitude filament oscillations can be excited through several mechanisms that transfer energy and momentum to the filament plasma. Among these, large-scale Moreton and extreme-ultraviolet (EUV) waves provide impulsive pressure perturbations \citep{First2012ApJ...745L..18A,ShenLiu2012WaveNature,shen2014ApJ...786..151S,Dai2023Polarization}. Small-scale EUV waves can also excite filament oscillations \citep{Shen2017SmallWave}. In such wave-driven events, the local direction of the disturbance relative to the filament spine and the supporting magnetic configuration determine whether transverse, longitudinal, or mixed oscillations are excited \citep{shen...2014ApJ...795..130S,pan..2025MNRAS.542.1308P,Liakh2023Excitation,wave.2025A&A...696A.158L}. Besides wave forcing, coronal jets commonly excite longitudinal oscillations by pushing plasma along the filament spine \citep{Luna2014Seismology,Joshi2023Jet}. In some events, however, jet impacts also excite transverse motions, leading to simultaneous longitudinal and transverse oscillations within the same filament \citep{Zhang2017JetModes,Tan2023JetModes}. Numerical simulations further show how reconnection near a filament channel supplies energy for such excitation by launching Alfv{\'e}nic perturbations, pressure fronts, and jets that excite large-amplitude longitudinal and transverse oscillations in parts of the prominence \citep{LunaMoreno2021Jet}. Another proposed driver is impulsive footpoint heating, which can generate evaporation flows that displace the cool plasma and initiate longitudinal oscillations \citep{Longitudinal...750L...1L}.

Following an impulsive excitation, filament oscillations often decay over a few periods \citep{Arregui...2018LRSP...15....3A}. The relevant damping mechanisms depend on the oscillation mode and plasma conditions. For example, resonant absorption can attenuate transverse oscillations \citep{resonant...2008ApJ...682L.141A}, whereas radiative losses \citep{cool2013A&A...554A.124Z}, mass accretion \citep{Luna2014Seismology}, and, in sufficiently weak magnetic fields, wave leakage \citep{wave...2019ApJ...884...74Z} can damp longitudinal oscillations. However, prolonged oscillations associated with repeated magnetic reconnection suggest that further energy input can counteract damping \citep{chen...2008A&A...484..487C}. Consistent with this picture, observations and hydrodynamic simulations indicate that quasi-periodic jets can maintain decayless longitudinal oscillations through repeated energy input \citep{Ni2022DecaylessJets}. Interpreting the subsequent amplitude evolution therefore requires considering both damping and possible additional driving.

Nonlinear effects provide a possible route for energy transfer from transverse waves to longitudinal motions \citep{Nakariakov2021SSRv..217...73N,2of023ApJ...944..210O}. In particular, spatial gradients in the wave magnetic pressure can exert a field-aligned ponderomotive force, driving flows and redistributing plasma \citep{Density2004ApJ...610..523T,all2021ApJ...922...60S,ac..2021A&A...654A..33W}. The resulting plasma redistribution can, in turn, modify the gas pressure along the magnetic field. Recently, \citet{dai...2026ApJ...999L..23D} reported observational evidence for nonlinear conversion of a large-amplitude propagating kink wave into antiphase longitudinal oscillations at the two ends of a quiescent prominence. Their study highlights the need to resolve the plasma response along the filament when investigating transverse-to-longitudinal mode conversion.

Despite this progress, how a neighboring coronal loop may supply additional energy to transverse filament oscillations after their initial excitation remains poorly constrained by observations. It is also unclear whether axial plasma transport and accumulation provide an intermediate step between transverse enhancement and the onset of longitudinal oscillations. Here, we use observations from the Solar Dynamics Observatory (SDO; \citealt{SDO1}) to investigate a filament whose transverse oscillations were excited by an EUV wave and later strengthened as a neighboring coronal loop approached and receded. By following the loop motion, kink wave propagation, plasma transport and accumulation, and the onset of longitudinal oscillations, we assess the possible additional driving by the loop--filament interaction and explore a possible route to transverse-to-longitudinal mode conversion through plasma redistribution.

\section{Observations and data analysis}

We used EUV images from the Atmospheric Imaging Assembly (AIA; \citealt{AIA1}) and line-of-sight (LOS) magnetograms from the Helioseismic and Magnetic Imager (HMI; \citealt{him1}), both on board SDO. The AIA EUV images have a pixel size of $0.6^{\prime\prime}$, a spatial resolution of approximately $1.5^{\prime\prime}$, and a cadence of 12 s. Images in the 304 and 211 {\AA} channels were used to examine the filament morphology and motions, while the 171 {\AA} images were used to track the neighboring coronal loop and the longitudinal oscillations of the quiescent filament. The HMI magnetograms, with a cadence of 45 s and a pixel size of approximately $0.5^{\prime\prime}$, provided the photospheric magnetic context for the filaments and the loop. To characterize the flare, we also used soft X-ray (SXR) measurements from the X-Ray Sensor on the Geostationary Operational Environmental Satellite (GOES) series \citep{Woods2024XRS}, provided by the National Oceanic and Atmospheric Administration (NOAA). Coronal observations from the Large Angle and Spectrometric Coronagraph (LASCO; \citealt{1995SoPh..162..357B}) on board the Solar and Heliospheric Observatory (SOHO) provide additional evidence for the eruption. Radio dynamic spectra during the eruption were obtained at the Australia-ASSA ground-based station with a 0.25 s cadence.

\section{Results}

\begin{figure}[t!]
  \plotone{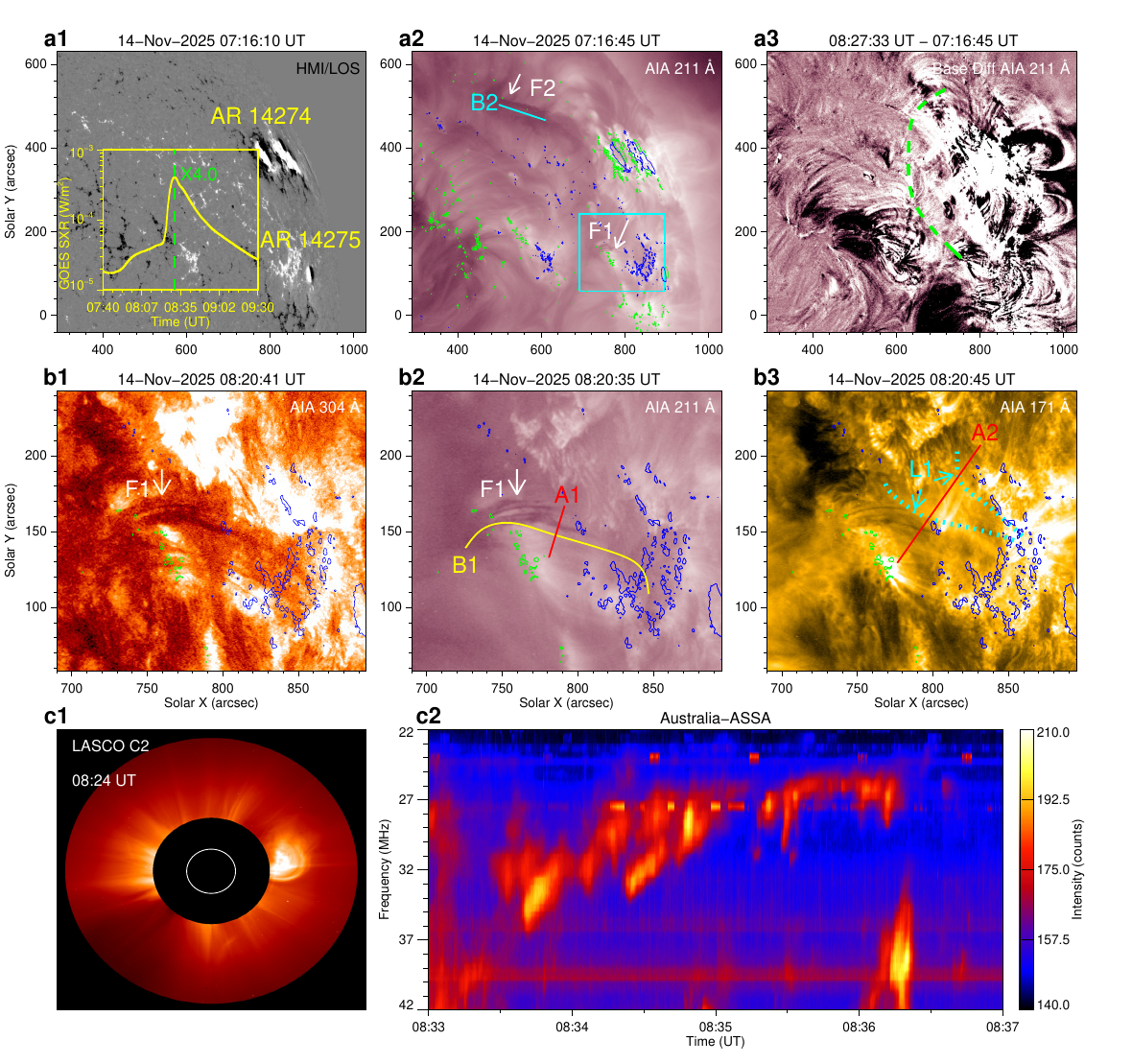}
  \caption{Overview of the active regions, filaments, and associated flare. (a1) HMI LOS magnetogram showing ARs 14274 and 14275. The inset shows the GOES SXR flux during the X4.0 flare, with the green dashed line marking its peak. (a2) AIA 211 {\AA} image showing F1 and F2 (white arrows). The cyan line \textbf{B2} marks the slice used for Figure~\ref{5}(a2), and the cyan rectangle outlines the enlarged region shown in (b1--b3), Figure~\ref{3}, and Figures~\ref{4}(a1--a3). (a3) AIA 211 {\AA} base-difference image at 08:27:33 UT relative to 07:16:45 UT. The green dashed curve marks the EUV wavefront. (b1--b3) Enlarged AIA 304, 211, and 171 {\AA} images, respectively. The cyan dashed curves in (b3) trace L1. The straight red lines \textbf{A1 and A2} in (b2) and (b3) mark the slices used for Figures~\ref{2}(a1-a2) and \ref{2}(a3), respectively. The yellow curve \textbf{B1} in (b2) marks the slice used for Figure~\ref{5}(a1). In (a2) and (b1--b3), green and blue contours show the HMI LOS magnetic field at $+200$ and $-200$ G, respectively. (c1) Image from LASCO C2 highlighting the CME. (c2) Radio dynamic spectra during the eruptive flare. An animation of the 171 {\AA}, 304 {\AA}, 211 {\AA} and base-difference 211 {\AA} images (from 08:00 UT to 10:30 UT) observed by SDO/AIA is available. The real time duration of the animation is 8 seconds.}
  \label{1}
\end{figure}

On 2025 November 14, two active regions (ARs), NOAA 14274 and 14275, were located in the northwest quadrant of the solar disk (Figure~\ref{1}(a1)). The AIA 211 {\AA} image shows two filaments with approximately east--west spines, labeled F1 and F2 (Figure~\ref{1}(a2)). F1 was an AR filament in AR 14275, south of AR 14274, whereas F2 was a quiescent filament in the quiet Sun east of AR 14274. In the enlarged images, the two apparent endpoints of F1 lie in opposite-polarity regions (Figures~\ref{1}(b1--b2)). A neighboring coronal loop, L1, is visible in the AIA 171 {\AA} image (cyan dashed curves in Figure~\ref{1}(b3)). Its southern footpoint lies in the same positive-polarity region as one endpoint of F1.

\begin{figure}[t!]
  \plotone{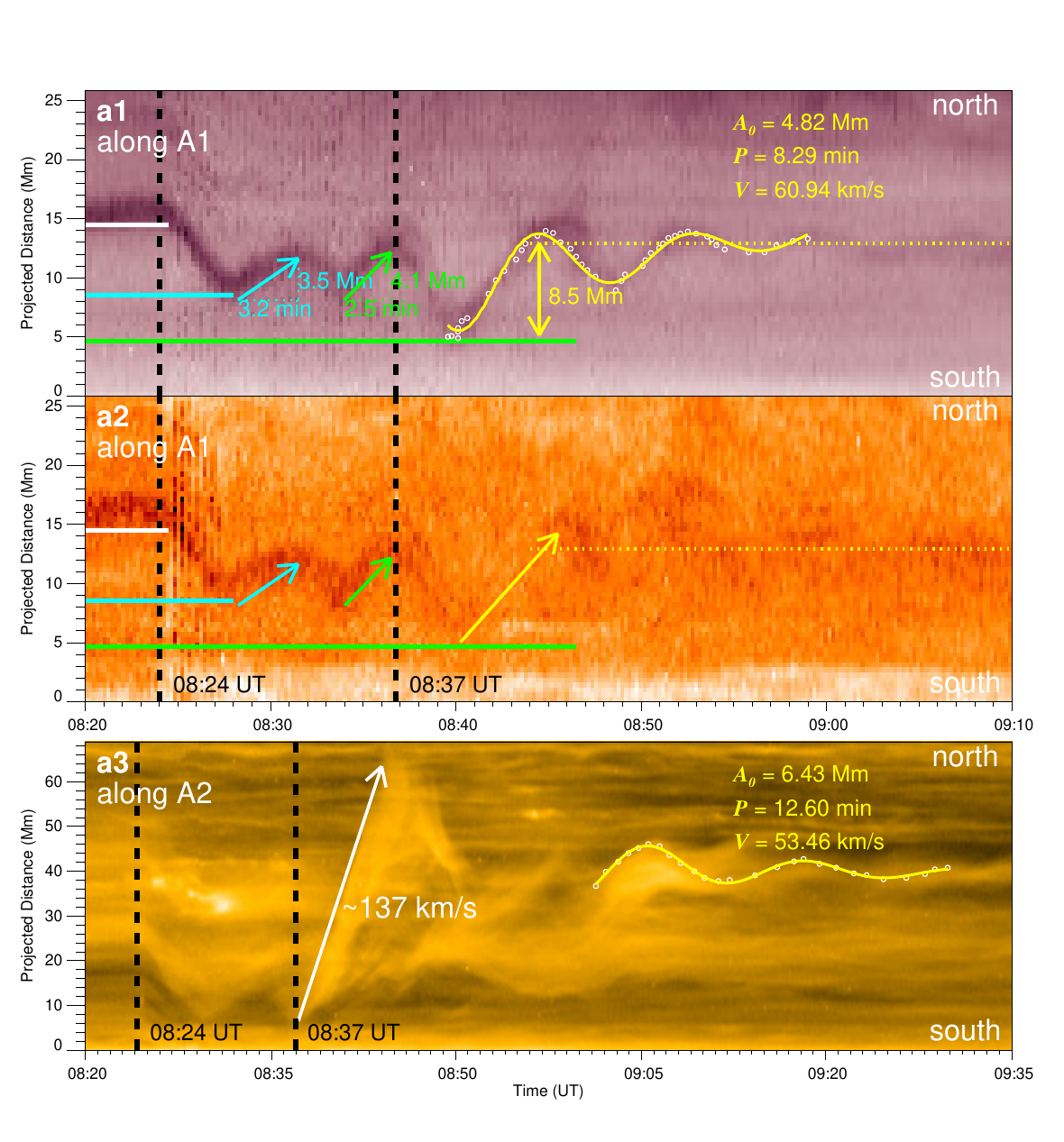}
  \caption{Transverse motions of F1 and L1. (a1) Time--distance diagram from AIA 211 {\AA} images along the slice A1 in Figure~\ref{1}(b2). (a2) Time-distance diagram similar to (a1), but from AIA 304 {\AA} images. The white horizontal line marks the initial equilibrium position of F1. The cyan and green horizontal lines mark its southernmost positions during the approach and recession of L1, respectively. The cyan and green arrows connect the successive extreme used to estimate the initial oscillation parameters. White circles show the subsequently tracked positions, and the solid yellow curve is the damped sinusoidal fit. The yellow dotted line marks the new equilibrium position, and the yellow double-headed arrow indicates the maximum observed southward displacement from it. The fitted parameters are annotated. (a3) Time--distance diagram of L1 from AIA 171 {\AA} images along the slice A2 in Figure~\ref{1}(b3). The white arrow marks the northward rebound of L1. The black vertical dashed lines mark the initial excitation at 08:24 UT and the motion reversal at 08:37 UT.}
  \label{2}
\end{figure}

AR 14274 produced an X4.0 flare that started at 07:44 UT and peaked at 08:30 UT according to the NOAA flare reports (inset in Figure~\ref{1}(a1)). This flare was eruptive and was accompanied by a CME (Figure \ref{1}(c1)). According to the SOHO/LASCO CME catalog\footnote{\url{https://cdaw.gsfc.nasa.gov/CME_list/}}, the CME had a linear speed of 1308 km s$^{-1}$. A type II radio burst was also identified in the dynamic spectrum obtained at the Australia-ASSA ground-based station\footnote{\url{https://www.e-callisto.org/}}. Its frequency drifted slowly from $\sim$35 to $\sim$25 MHz during 08:33:30-08:36:30 UT (Figure \ref{1}(c2)). An associated coronal EUV wave is visible in the AIA 211 {\AA} base-difference image at 08:27:33 UT (Figure~\ref{1}(a3)). The wave excited different oscillation modes in the two filaments, with transverse oscillations in F1 and longitudinal oscillations in F2 beginning at about 08:24 UT (Figures~\ref{2}(a1) and \ref{5}(a2)). Given the approximately east--west spines and the locations of the filaments relative to AR 14274, the projected geometry suggests that the wave approached F1 more nearly across its spine and F2 more nearly along its spine. These different initial responses provide further observational support for the scenario proposed by \citet{shen...2014ApJ...795..130S}, in which the incoming wave direction relative to the filament spine influences the preferentially excited oscillation mode. We first examine the subsequent evolution of F1 and L1, and then compare the longitudinal oscillations of the two filaments.

The time--distance diagrams along the slices \textbf{A1 and A2} in Figures~\ref{1}(b2--b3) resolve the motions of F1 and L1 (Figure~\ref{2}). F1 began moving southward at about 08:24 UT and reached its first southernmost position at 08:28 UT, approximately 6 Mm from its initial equilibrium position (cyan and white lines in Figure~\ref{2}(a1)). It then underwent irregular transverse motions while L1 approached from the north in projection (Figure~\ref{2}(a3)). During this approach, two successive trough-to-peak excursions of F1 covered 3.5 and 4.1 Mm in 3.2 and 2.5 min, respectively (cyan and green arrows in Figure~\ref{2}(a1)). Treating each interval as half a cycle of harmonic motion gives periods of 6.4 and 5.0 min and displacement amplitudes of 1.75 and 2.05 Mm. The corresponding velocity amplitudes, estimated using $V_{\mathrm{amp}}=2\pi A/P$, increase from 28.6 to 42.9 km s$^{-1}$. These dynamics are clearly visible in the time-distance diagram made from 211 {\AA} images (Figure \ref{2}(a1)). In the time-distance diagrams obtained from the 304 {\AA} images (Figure \ref{2}(a2)), similar oscillatory behavior was present.

At about 08:37 UT, both structures reversed their directions of motion. L1 receded northward from F1 at the projected speed of about 137 km s $^{-1}$ (white arrow in Figure~\ref{2}(a3)), while F1 moved southward from its northernmost position. By about 08:40 UT, F1 had reached approximately 10 Mm south of its initial equilibrium position (green line in Figure~\ref{2}(a1)). It subsequently oscillated about a new equilibrium position, marked by the yellow dotted line. The maximum observed southward displacement from this new equilibrium was 8.5 Mm. To quantify the subsequent oscillations, we manually traced the trajectory of F1 (white circles) and fitted it with a damped sinusoidal function,
\begin{equation}
 y(t)=y_0+A_0 e^{-(t-t_0)/\tau}\sin\!\left[\frac{2\pi}{P}(t-t_0)+\phi_0\right],
\end{equation}
where $y_0$ is the equilibrium position, $A_0$ is the initial displacement amplitude, $\tau$ is the damping time, $P$ is the oscillation period, $\phi_0$ is the initial phase, and $t_0$ is the starting time of the fit. The fit gives $A_0=4.82$ Mm and $P=8.29$ min, corresponding to an estimated initial velocity amplitude of $V_0=2\pi A_0/P\approx60.9$ km s$^{-1}$. Thus, the estimated velocity amplitude increased during both the approach and the recession of L1. We noted that L1 also underwent oscillation after the interaction. We traced its trajectory (white circles) and fitted it with the same damped sinusoidal function used for F1, obtaining a period of about 12~min and a velocity amplitude of about 53~km~s$^{-1}$.

\begin{figure}[t!]
  \plotone{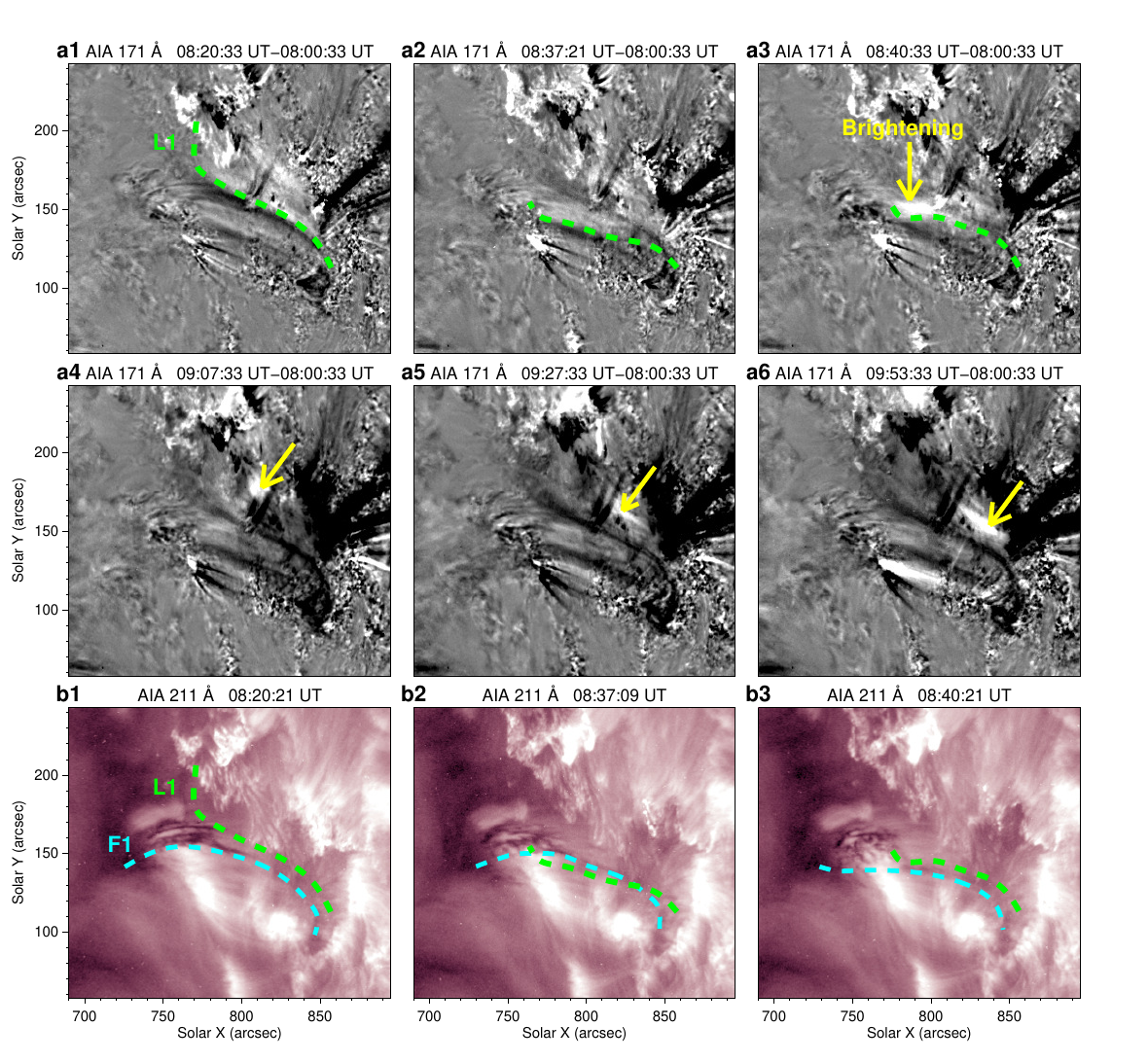}
  \caption{Evolution of L1 and its projected position relative to F1. (a1--a6) AIA 171 {\AA} base-difference images using the 08:00:33 UT image as the reference. Green dashed curves in (a1--a3) trace L1, and yellow arrows mark bright emission along the loop. (b1--b3) AIA 211 {\AA} images closest in time to (a1--a3), respectively. The green curves traced from the 171 {\AA} images are overlaid on the 211 {\AA} images, while the cyan dashed curves trace F1. These outlines show the changing projected separation between the two structures.}
  \label{3}
\end{figure}

To examine this association more closely, we compared the projected positions of L1 and F1 in nearly simultaneous 171 and 211 {\AA} images (Figure~\ref{3}). The outline of L1, traced in the 171 {\AA} base-difference images, was overlaid on the corresponding 211 {\AA} images. The two structures were initially separated, overlapped in projection near 08:37 UT, and separated again as L1 receded (Figures~\ref{3}(b1--b3)). A localized brightening is visible along L1 at 08:40:33 UT, after the reversal (Figure~\ref{3}(a3)). Later frames show bright emission at successive positions along the loop (Figures~\ref{3}(a4--a6)).

\begin{figure}[t!]
  \plotone{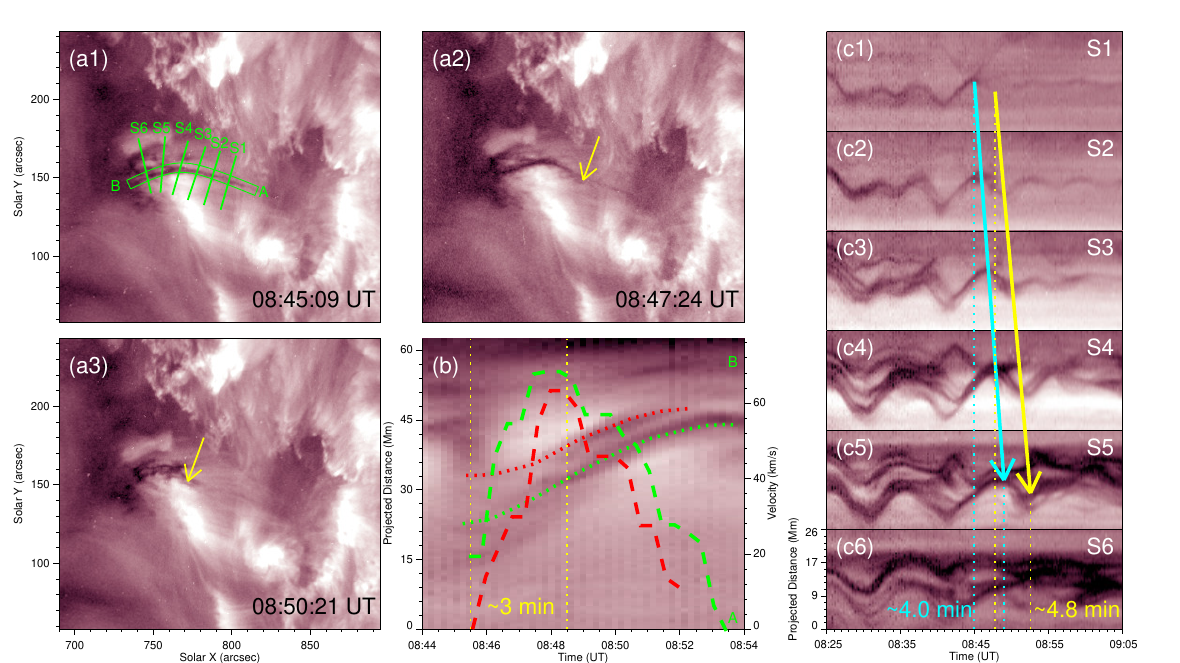}
  \caption{Kink wave propagation and axial plasma transport in F1. (a1--a3) AIA 211 {\AA} images showing the evolving filament. In (a1), the green straight lines mark the transverse slices S1--S6, and the curved strip A--B follows the filament spine. Yellow arrows in (a2--a3) mark the transverse trough. (b) Time--distance diagram along A--B, with projected distance increasing from the western endpoint A to the eastern endpoint B. The green and red dotted curves trace the projected positions of two moving features (left axis), and the dashed curves of the same colors show their corresponding projected velocities (right axis). The yellow vertical dotted lines mark an acceleration interval of approximately 3 min. (c1--c6) Time--distance diagrams along S1--S6, respectively. The cyan and yellow arrows follow a common peak and trough from S1 to S5, respectively, and the vertical dotted lines indicate their corresponding travel times of approximately 4.0 and 4.8 min. An animation of the 211 {\AA}, 171 {\AA}, and 304 {\AA} images (from 08:00 UT to 11:00 UT) observed by SDO/AIA is available. The real time duration of the animation is 6 seconds.}
  \label{4}
\end{figure}

To examine the spatial evolution of F1 after the reversal, we placed six transverse slices, S1--S6, at projected intervals of approximately 7 Mm from west to east (Figure~\ref{4}(a1)). The resulting time--distance diagrams show that the northern and southern threads moved in opposite transverse directions at about 08:37 UT, most clearly in Figures~\ref{4}(c3--c6). Subsequently, both the peak (cyan arrow) and the trough (yellow arrow) appeared at progressively later times from S1 to S5. This systematic delay indicates eastward propagation of the enhanced transverse disturbance along the spine as a kink wave. The trough traversed a projected distance of 28 Mm in 4.8 min, giving a projected phase speed of approximately 97 km s$^{-1}$. The peak covered the same distance in 4.0~min, corresponding to a projected phase speed of approximately 117~km~s$^{-1}$.

During the wave's passage, plasma in the middle section of F1 was transported eastward and accumulated in its eastern portion (Figures~\ref{4}(a1--a3)). To quantify the axial motion, we traced two moving features in the time--distance diagram along the curved slice A--B (Figure~\ref{4}(b)). The dotted curves show their positions, and the dashed curves show their projected velocities, \(v_{\mathrm{proj}}=\mathrm{d}s_{\mathrm{proj}}/\mathrm{d}t\), where \(s_{\mathrm{proj}}\) is the projected distance along A--B. Both features accelerated over approximately 3 min, and the mean of their peak projected speeds was about 60 km s$^{-1}$. This acceleration interval overlapped the early part of the tracked wave trough's passage through the transverse slices. The tracked eastward motions weakened toward 08:53 UT.

Following this eastward transport and accumulation, longitudinal oscillations and westward drainage appeared in F1 after about 08:53 UT (Figure~\ref{5}(a1)). Along the filament spine, some material drained westward (white arrows), while other material was initially displaced westward and then oscillated longitudinally. Fits to three individually tracked features give mean values of approximately 53 min, 6 Mm, and 12 km s$^{-1}$ for the period, initial displacement amplitude, and velocity amplitude, respectively.

For comparison, the longitudinal oscillations of F2 began at about 08:24 UT, close to the onset of the transverse oscillations of F1 and well before the onset of longitudinal oscillations in F1 (Figure~\ref{5}(a2)). The fitted period, initial displacement amplitude, and velocity amplitude of F2 are 15.6 min, 4.7 Mm, and 31.6 km s$^{-1}$, respectively. F2 completed approximately 2.5 discernible cycles with decreasing amplitude and showed no subsequent enhancement during the plotted interval. Thus, although the same EUV wave initially disturbed both filaments, the longitudinal response of F1 developed only after its transverse enhancement and axial plasma transport.

\begin{figure}[t!]
  \plotone{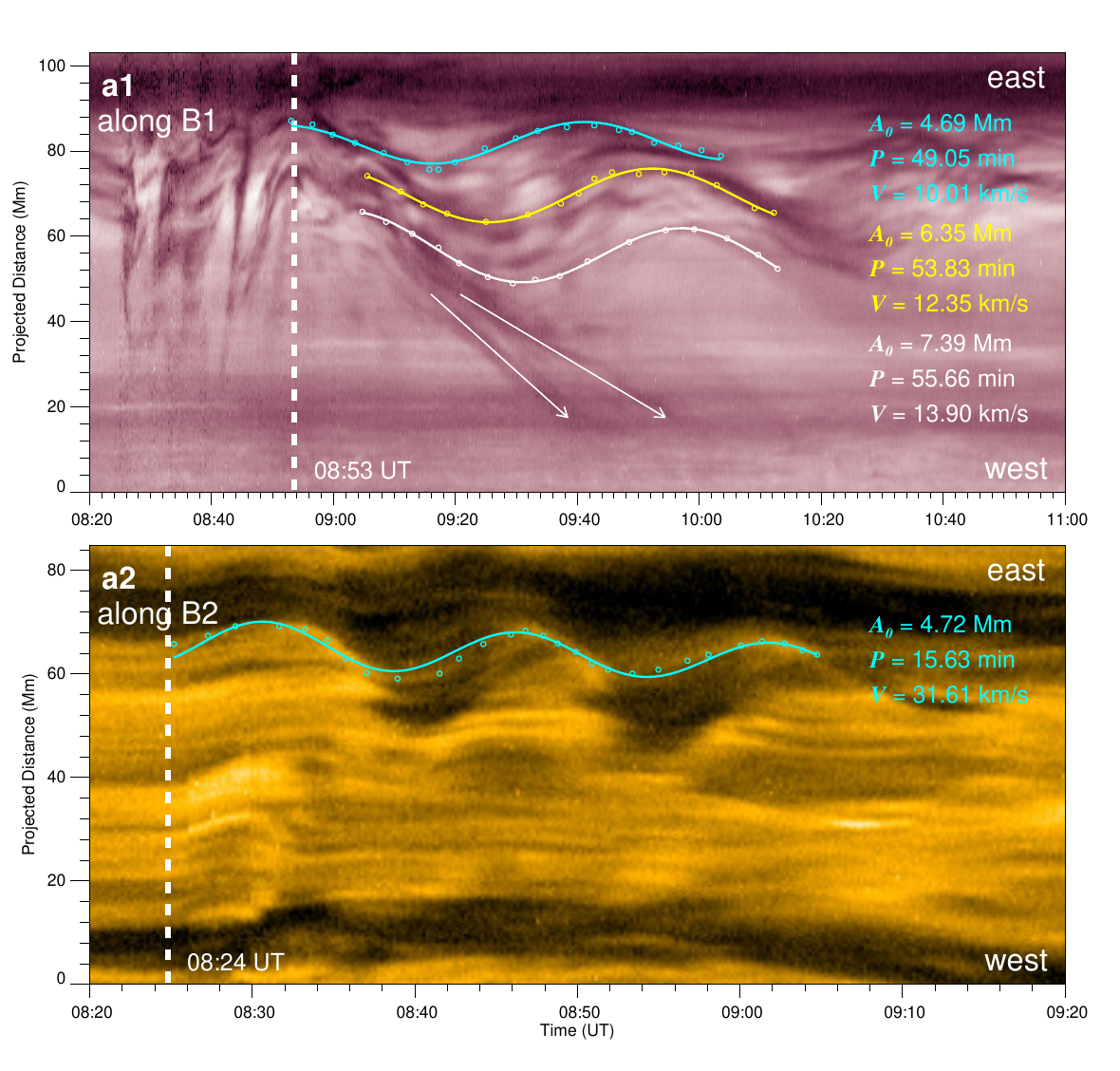}
  \caption{Longitudinal oscillations of F1 and F2. (a1) Time--distance diagram of F1 from AIA 211 {\AA} images along the yellow curve (slice B1) in Figure~\ref{1}(b2). Cyan, yellow, and white open circles mark three tracked oscillating features, and the solid curves of matching colors show their fits. White slanted arrows mark westward drainage. (a2) Time--distance diagram of F2 from AIA 171 {\AA} images along the cyan line (slice B2) in Figure~\ref{1}(a2). Cyan circles show the tracked positions, and the solid curve is the fit. The vertical white dashed lines mark the respective onsets of longitudinal oscillations at about 08:53 UT in F1 and 08:24 UT in F2. The fitted initial displacement amplitude $A_0$, period $P$, and estimated velocity amplitude $V$ are annotated in matching colors. Projected distance increases eastward in both panels.}
  \label{5}
\end{figure}

\section{Summary and discussion}

\begin{figure}[ht!]
  \plotone{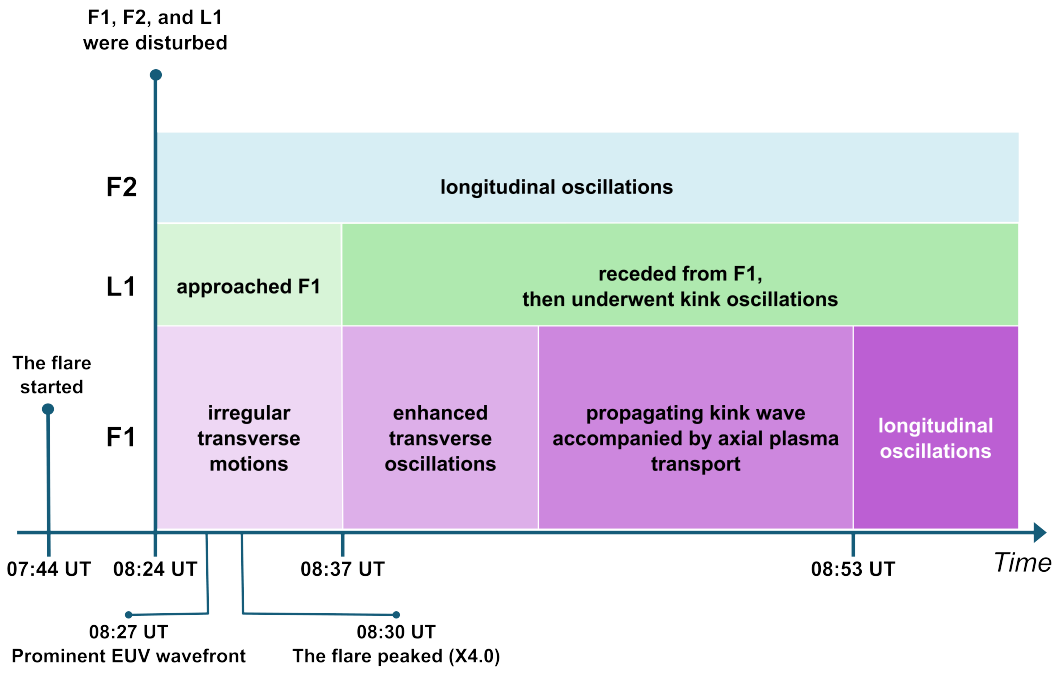}
  \caption{Timeline of the X4.0 flare, the associated EUV wave, and the dynamics of F1, F2, and L1.}  \label{6} 
\end{figure}

The EUV wave associated with the X4.0 flare on 2025 November 14 excited transverse oscillations in F1 and longitudinal oscillations in F2. F1 subsequently underwent transverse enhancement as the neighboring loop L1 approached and receded. An eastward-propagating kink wave was accompanied by axial plasma transport and accumulation in the eastern portion of F1, followed by westward motions and longitudinal oscillations. In contrast, the initially excited longitudinal oscillations of F2 decayed without a later enhancement during the observed interval. The evolution of F1 therefore provides a case for examining additional local driving and a possible connection between the two oscillation modes. The timeline of all the phenomena is illustrated in Figure~\ref{6}.

The estimated transverse velocity amplitude of F1 increased from 28.6 to 42.9 km s$^{-1}$ during the approach of L1 and to 60.9 km s$^{-1}$ during its recession (Figure~\ref{2}). In the harmonic approximation, the maximum kinetic energy per unit mass scales as $E_{k,\max}/m=V_{\mathrm{amp}}^2/2$ \citep{decayless.2022MNRAS.513.1834Z}. The latter increase thus corresponds to a ratio of $(60.9/42.9)^2\approx2.0$ in the estimated projected specific kinetic energy. This comparison depends on the harmonic treatment of the initial irregular motions and the projection of the measured velocities. The accompanying period changes, from 6.4 to 5.0 min and then to 8.29 min, may reflect changes in the effective restoring force or inertia \citep{Nakariakov2021SSRv..217...73N,p.i...2018NatSR...8.4471S}. Together with the projected encounter of F1 and L1, these changes suggest an additional energy input associated with the loop--filament interaction.

A possible interpretation is that the approach of L1 compressed the intervening magnetic field and strengthened the effective restoring force on F1. Relaxation of the compressed field could then have transferred stored magnetic energy to the motions of both structures. A local pressure enhancement within F1 could also account for the opposite transverse displacements of its northern and southern threads (Figures~\ref{2} and \ref{4}). This scenario assumes that the projected approach corresponds to a physical interaction. The three-dimensional separation and magnetic-field changes have not been measured. The brightening along L1 after its reversal may be associated with energy transport or dissipation, but its intensity evolution alone does not identify the energy-release mechanism.

Nonlinear wave pressure offers a possible link between the kink wave and the axial plasma acceleration \citep{ac..2021A&A...654A..33W,dai...2026ApJ...999L..23D}. For an instantaneous transverse magnetic perturbation $b_{\perp}$, a simplified wave-pressure estimate gives $a_{\parallel}\simeq-(2\mu_0\rho_0)^{-1}\partial b_{\perp}^2/\partial s$, where $s$ is distance along the background magnetic field, $\rho_0$ is the background plasma density, and $\mu_0$ is the magnetic permeability of free space. Using the kink-wave phase speed $v_{\mathrm{ph}}$ as an Alfv{\'e}nic speed scale, and assuming a common spatial scale $L$ for the transverse deformation and the wave-pressure variation, gives
\begin{equation}
 |a_{\parallel}|\sim\frac{v_{\mathrm{ph}}^2 A_{\perp}^2}{2L^3},
\end{equation}
where $A_{\perp}$ is the characteristic transverse displacement amplitude.

For an order-of-magnitude estimate, we use $v_{\mathrm{ph}}\approx97$ km s$^{-1}$ and the observed maximum displacement of 8.5 Mm as a proxy for $A_{\perp}$. Although the peak propagation yields a higher phase speed (117~km~s$^{-1}$), we adopt the lower trough-derived value to obtain a conservative estimate. With $P\approx8.29$ min, adopting $L\approx\lambda/4=v_{\mathrm{ph}}P/4$ gives $L\approx12.1$ Mm and $|a_{\parallel}|\approx194$ m s$^{-2}$. Here, $\lambda/4$ is a harmonic reference scale corresponding to the separation between adjacent maxima and minima of the instantaneous wave magnetic pressure in a linearly polarized harmonic wave. An acceleration of this magnitude maintained eastward for $t_{\mathrm{acc}}\approx3$ min would produce $\Delta v_{\parallel}\sim|a_{\parallel}|t_{\mathrm{acc}}\approx35$ km s$^{-1}$, comparable in order of magnitude to the observed changes in projected axial speed (Figure~\ref{4}(b)). The inferred acceleration scales as $A_{\perp}^2/L^3$, while the sign and duration of a net force depend on the evolving wave-pressure profile. The estimate therefore supports the feasibility of a ponderomotive contribution. Establishing this driving would require reconstructing the pressure gradient and comparing the wave arrival with the onset of plasma acceleration at the same locations.

The observed eastward transport and accumulation suggest a further step in the excitation of the later longitudinal oscillations. Within this interpretation, plasma accumulation can raise the gas pressure in the eastern portion of F1 and thereby strengthen the westward pressure-gradient force. The resulting pressure imbalance may initiate the westward displacement, after which gravity projected along the magnetic dips can provide the restoring force for longitudinal oscillations. Material that leaves the dips may instead drain along the supporting field. The coexistence of longitudinal oscillations and drainage has been reported in other filaments \citep{2017ApJ...842...27Z,Dai2021Drainage}. Testing the proposed pressure-driven displacement requires constraints on the plasma density and temperature near the accumulation site.

As a complementary diagnostic, the longitudinal periods constrain the curvature of the supporting magnetic dips if gravity dominates the restoring force \citep{pan..2025MNRAS.542.1308P,lon..2022A&A...660A..54L,Dai2025EndView}. In the modified pendulum model,
\begin{equation}
 R=\frac{g_{\odot}P_{\mathrm{L}}^2}{4\pi^2[1-(P_{\mathrm{L}}/P_{\odot})^2]},
 \qquad B_{\mathrm{L,min}}=\sqrt{\mu_0\rho g_{\odot}R},
\end{equation}
where $P_{\mathrm{L}}$ is the longitudinal period, $g_{\odot}=274$ m s$^{-2}$ is the solar surface gravity, $P_{\odot}=167$ min is the model's limiting period, and $\rho$ is the filament mass density. Periods of 53 and 15.6 min give $R\approx78$ and 6.1 Mm for F1 and F2, respectively. Adopting $\rho=10^{-13}$ g cm$^{-3}$ gives magnetic-field lower limits of approximately 16.4 and 4.6 G from magnetic-tension support. These estimates depend on the pendulum approximation and, for the field-strength bounds, the assumed density. The contrasting dip curvatures may suggest different supporting magnetic configurations, possibly a sheared arcade for F1 and a flux rope for F2. F1's longitudinal oscillation period ($\sim$53~min) is close to the 52~min period reported by \citet{Zhang2012Longitudinal} in an active-region prominence, suggesting similar dip curvature.

In previous numerical simulations, \citet{2020A&A...637A..75L} showed that a vertical perturbation excited not only vertical motions but also pronounced longitudinal oscillations along the magnetic field (see their Figs. 6 and 7), and they suggested coupling between the two modes as one possible explanation for this evolution. Observationally, \citet{dai...2026ApJ...999L..23D} recently reported evidence for nonlinear conversion of a large-amplitude propagating kink wave into antiphase longitudinal oscillations at the two ends of a quiescent prominence, which further supports the occurrence of mode conversion in filaments. However, unlike previous work, transverse-to-longitudinal mode conversion in our event did not occur initially but occurred only after the interaction with the neighboring loop, during which the transverse oscillation was amplified. In addition, we directly detected plasma transport and accumulation along the filament during this conversion for the first time, which are important intermediate processes in transverse-to-longitudinal mode conversion. Our work provides insight into how mode conversion occurs and suggests that the interaction with the neighboring loop could have contributed to mode conversion in the filament.

\begin{acknowledgments}
  We are grateful to the referee for the valuable suggestions. This work was supported by the National Natural Science Foundation of China (grant Nos. 12573059 and 12173083), the Specialized Research Fund for the State Key Laboratory of Solar Activity and Space Weather, and the Science and Technology Program of Guangdong Province (grant No. 2025B1212050001). We thank the SDO/AIA and SDO/HMI teams for making the observations available, and NOAA for providing the GOES SXR data.
\end{acknowledgments}

\bibliography{20251114paper.bib}{}
\bibliographystyle{aasjournalv7}

\end{document}